\PassOptionsToPackage{tbtags}{amsmath}
\documentclass[aps,prl,reprint,noeprint,superscriptaddress,amsmath,amssymb]{revtex4-2}
\usepackage{graphicx}
\usepackage{microtype}
\usepackage{xcolor}
\usepackage{tikz}
\usetikzlibrary{arrows.meta}
\usepackage[hidelinks]{hyperref}
\hypersetup{pdftitle={Holographic Entanglement Distinguishes Spacetime from Space},pdfauthor={Xin-Xiang Ju and Eli Root}}

\newcommand{\PRLhead}[1]{\par\textit{#1}---\ignorespaces}
\newcommand{\PRLnote}[1]{%
  \par\phantomsection\addcontentsline{toc}{section}{#1}%
  \PRLhead{#1}}
\newcommand{\PRLsubhead}[1]{\par\textup{#1}:\ \ignorespaces}
\newcounter{theorem}
\newenvironment{theorem}[1][]{%
  \par\refstepcounter{theorem}%
  \PRLhead{Theorem~\thetheorem\ (#1)}}{\par}
\newcommand{\PRLqed}{\unskip\nobreak\hfill\(\blacksquare\)}

\newcommand{\tsurf}{\widetilde{\gamma}}

\definecolor{LeanVerifyBorder}{HTML}{1E6A8D}
\definecolor{LeanVerifyBackground}{HTML}{EFF8FC}
\newcommand{\leanverifiedbox}[1]{%
  \par\medskip
  \noindent\begingroup
  \setlength{\fboxsep}{7pt}%
  \setlength{\fboxrule}{0.8pt}%
  \fcolorbox{LeanVerifyBorder}{LeanVerifyBackground}{%
    \begin{minipage}{\dimexpr\linewidth-2\fboxsep-2\fboxrule\relax}
      \small
      \textcolor{LeanVerifyBorder}{\textbf{\checkmark\ Lean verification}}\par\smallskip
      #1
    \end{minipage}%
  }%
  \endgroup
  \par\medskip
}

\begin{document}
\setcounter{secnumdepth}{1}

\title{Holographic Entanglement Distinguishes Spacetime from Space}
\author{Xin-Xiang Ju}
\email{juxinxiang21@mails.ucas.ac.cn}
\affiliation{Chen-Ning Yang Institute for Advanced Study, Tsinghua University, Beijing, China}
\author{Eli Root}
\email{eli.root@gmail.com}
\affiliation{Independent Researcher}

\begin{abstract}
We show that entanglement entropies on a single boundary Cauchy slice can
reveal the time direction of the bulk. In pure AdS\(_4\), we construct a
collection of boundary regions whose entropies cannot be simultaneously
reproduced by the Ryu--Takayanagi (RT) formula on any bulk spatial slice.
For this configuration, the covariant Hubeny--Rangamani--Takayanagi (HRT)
formula yields entropies that violate the five-party conditional Ingleton
inequality, a holographic entropy inequality obeyed by all RT entropies.
Our analytic calculation reveals that the leading violation arises from
a cross term between the shear tensors of two HRT surfaces. Our findings
establish that the HRT and RT entropy cones are distinct, resolving a
question that has remained open for over a decade. Remarkably, the HRT
entropy cone is not even contained in the stabilizer entropy cone,
revealing the necessity of nonlocal magic in covariant holography.
\end{abstract}

\maketitle

\section{Introduction}

\emph{Can boundary entanglement detect bulk time?}
One of the most profound insights of the AdS/CFT
correspondence~\cite{Maldacena,GKP,Witten} is the idea that the spatial
geometry of the bulk emerges from the entanglement structure of the
boundary quantum state~\cite{RT,VanRaamsdonk,MaldacenaSusskind}.
\emph{If space emerges from entanglement, can time emerge from
entanglement as well}~\cite{CzechOlivasWang,CovariantThreads,Grado-White:2025jci}\emph{?}
In this work, we provide an affirmative answer in a precise,
information-theoretic sense. We show that boundary entropies alone can
rule out any purely spatial realization of the entanglement
structure~\footnote{A purely spatial realization here means a single
Riemannian geometry in which the Ryu--Takayanagi formula gives the
entropies of all unions of the chosen regions. Equivalently, the minimum
cuts of one graph with nonnegative edge weights must reproduce all these
entropies~\cite{Bao:2015bfa,Grado-White:2025jci}.}, thereby revealing the necessity of a bulk
time dimension. Remarkably, even when the bulk itself is static,
as in the AdS\(_4\) vacuum, time can be indispensable to the geometric
description of entanglement.

In the AdS/CFT correspondence, the Ryu--Takayanagi (RT) formula~\cite{RT}
relates the entanglement entropy of a boundary region \(A\) to the area
of a bulk surface \(\gamma_A\),
\[
 S_A=\frac{\operatorname{Area}(\gamma_A)}{4G_N},
\]
where \(\gamma_A\) is the minimal surface homologous to \(A\).
Its covariant generalization, the Hubeny--Rangamani--Takayanagi (HRT)
formula~\cite{HRT}, replaces the minimal surface with an extremal surface
whose two null expansions vanish. The distinction between the two
prescriptions becomes particularly significant when multiple regions on a
single boundary Cauchy slice are considered simultaneously. In the presence
of time-reflection symmetry, all RT surfaces lie on a common Riemannian
bulk Cauchy slice, whereas HRT surfaces need not~\cite{Grado-White:2025jci}.
The areas of HRT surfaces may therefore encode geometric information
about the time direction in the bulk.

Yet for over a decade, it remained unclear whether HRT surface areas encode
information about bulk spacetime that no RT geometry can
reproduce~\cite{Bao:2015bfa,Grado-White:2025jci}. The RT entropies of
multiple boundary regions obey a rich set of linear constraints known as
\emph{holographic entropy inequalities} (HEIs). Many HEIs can be violated by
general quantum states and thus provide nontrivial necessary conditions for
an RT description. Their systematic study has led to an extensive literature
on the \emph{holographic entropy cone}~\cite{Bao:2015bfa,Hernandez-Cuenca:2023iqh,Czech:2023xed,Czech:2024rco,Ju:2026lyu}.
While the monogamy of mutual information (MMI)~\cite{Hayden:2011ag} was
established for HRT via the maximin prescription~\cite{Wall:2012uf}, the
general validity of independent HEIs beyond MMI remained
open~\cite{Rota:2017ubr}. Nevertheless, substantial evidence accumulated in
favor of the conjecture that RT and HRT obey the same entropy inequalities.
This evidence included analytic results for broad classes of asymptotically
AdS\(_3\) spacetimes and extensive numerical tests for more complicated bulk
topologies~\cite{Czech:2019lps,Grado-White:2024gtx}, as well as proofs in
the membrane theory limit of holographic thermalization~\cite{Bao:2018wwd}
and for configurations admitting cooperating
time-sheets~\cite{Grado-White:2025jci}. More recently, a majorization criterion
was shown to rule out first-order violations of superbalanced HEIs
under a class of time-dependent bulk perturbations around
saturating vacuum light-cone configurations~\cite{Grimaldi:2025jad,Grimaldi:2026lbq,Czech:2026zca}.

We show analytically that the HRT entropies of five regions on a single
boundary Cauchy slice can violate a holographic entropy inequality.
Our construction involves small regions supported on two intersecting
boundary null sheets in the AdS\(_4\) vacuum. Expanding in the size of
these regions, we find that the leading nonvanishing contribution to the
conditional Ingleton expression is quartic, arises from a cross term
between two shear tensors, and can be strictly negative. The expression
remains negative on nearby spacelike Cauchy slices, implying a violation
of the \(n=5\) HEI \(i_8\)~\cite{Five}.
Remarkably, since all stabilizer states satisfy the conditional Ingleton
inequality~\cite{Linden:2013kal,Gross:2013yup,Song:2026kzi}, the resulting
entropy vector lies even outside the stabilizer entropy cone, ruling out
its realization by any stabilizer tensor network~\cite{Nezami:2016zni}.
Our result thus resolves a long-standing question in holography,
demonstrating that entanglement entropies on a single boundary Cauchy
slice can detect the bulk time direction.

\section{Preparation and conventions}

We first introduce the terminology and mathematical tools we need.
For five boundary regions \(H,1,2,3,4\), the conditional Ingleton
inequality reads~\(\Delta\geq 0\)~\footnote{By the chain rule, this is
\(I(A:B\mid CH)+I(A:B\mid DH)+I(C:D\mid H)-I(A:B\mid H)\geq 0\)
with \((A,B,C,D)=(3,4,1,2)\). Setting \(H=\varnothing\) gives the
standard Ingleton inequality.}, where
\begin{equation}\label{eq:delta}
\begin{split}
 \Delta\mathrel{:=}{}& I(1:2\mid H3)+I(1:2\mid H4)\\
          &-I(1:2\mid H34)+I(3:4\mid H12).
\end{split}
\end{equation}
In the null limit of our counterexample, the fourth term vanishes and the first three terms sum to a negative number, giving \(\Delta<0\).

The conditional Ingleton inequality follows from the five-party
HEI \(i_8\geq 0\)~\cite{Bao:2015bfa,Five,Seven}
and subadditivity:
\[
  \Delta=i_8+I(1:2)+I(3:4).
\]
Since HRT also obeys subadditivity, any HRT violation of the
conditional Ingleton inequality implies \(i_8<0\).

For affinely parametrized null geodesics with tangent \(k^\mu=dx^\mu/d\lambda\)
orthogonal to a surface in four dimensions, the area expansion \(\theta\)
of the congruence is described by Raychaudhuri's equation:
\[
  \frac{d\theta}{d\lambda}
  =-\frac12\theta^2-\sigma_{ab}\sigma^{ab}-R_{\mu\nu}k^\mu k^\nu.
\]
In pure \(\mathrm{AdS}_4\), \(R_{\mu\nu}k^\mu k^\nu=0\). On the extremal
surface at \(\lambda=0\), we have \(\theta(0)=0\) and
\(K^{(k)}_{ab}=\sigma_{ab}\), so
\[
  \left.\frac{d\theta}{d\lambda}\right|_{\lambda=0}
  =-\sigma_{ab}\sigma^{ab}=-\|\sigma\|^2.
\]

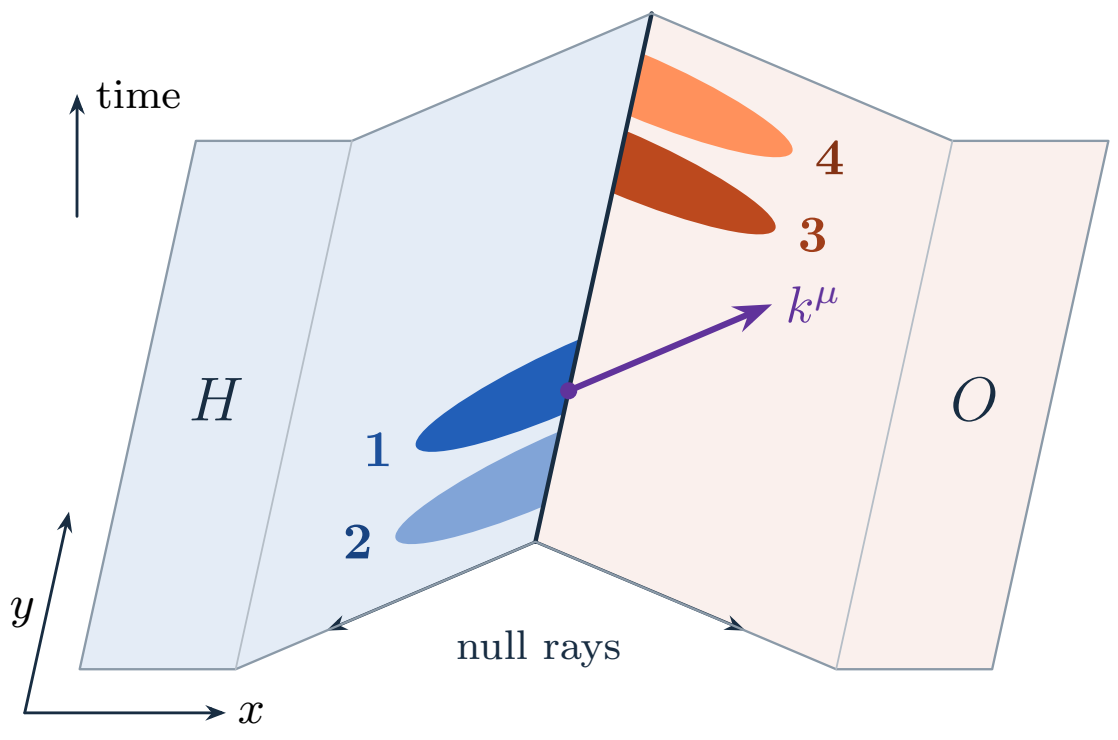
\begin{figure}
\resizebox{\columnwidth}{!}{%
\normalsize
\begin{tikzpicture}[font=\small, line join=round, line cap=round,
  frame/.style={draw=slate!75,line width=.45pt},
  axis/.style={-{Stealth[length=1.4mm]},draw=ink,line width=.55pt}]
  \definecolor{ink}{HTML}{182D42}
  \definecolor{slate}{HTML}{64788B}
  \definecolor{blueTooth}{HTML}{225FB8}
  \definecolor{redTooth}{HTML}{BC491E}
  \definecolor{normal}{HTML}{60339B}
  \def\sheet{(0,0)--(-1.62,-.76)--(-2.55,-.76)--(-2.55,2.39)
             --(-1.62,2.39)--(0,3.15)--(1.96,2.39)--(2.89,2.39)
             --(2.89,-.76)--(1.96,-.76)--cycle}
  \def\leftside{--(-1.62,2.39)--(-2.55,2.39)--(-2.55,-.76)--(-1.62,-.76)--cycle}
  \def\tooth{(0,-.185)..controls(.52,-.385)and(1.02,-.495)..(1.02,-.395)
               ..controls(1.02,-.295)and(.52,-.015)..(0,.185)}
  \pgfmathsetmacro{\ratioLeft}{1.62/1.96}
  \pgfmathsetmacro{\tiltLeft}{(1/\ratioLeft-1)*.76/1.96}
  \tikzset{left tooth/.style={
    x={({(-\ratioLeft+.22*\tiltLeft)*1cm},{\tiltLeft*1cm})},
    y={({.22cm/\ratioLeft},{1cm/\ratioLeft})}}}
  \begin{scope}[scale=1.14]
    \path[use as bounding box] (-3.55,-1.24) rectangle (4.243,3.16);
    \begin{scope}[y={(.22cm,1cm)}]
      \fill[redTooth!8] \sheet;
      \fill[blueTooth!12] (0,0)--(0,3.15)\leftside;
      \fill[blueTooth,shift={(0,.985)},left tooth] \tooth--cycle;
      \fill[blueTooth!57,shift={(0,.435)},left tooth] \tooth--cycle;
      \fill[redTooth,shift={(0,2.265)}] \tooth--cycle;
      \fill[orange!65!red!64,shift={(0,2.725)}] \tooth--cycle;
      \draw[ink,line width=.85pt] (0,0)--(0,3.15);
      \fill[normal] (0,.90) circle[radius=1.45pt];
      \draw[normal,line width=1.2pt,-{Stealth[length=2.6mm,width=1.85mm]}]
        (0,.90)--(1.10,1.416) node[right,inner sep=2pt,font=\normalsize] {\(k^\mu\)};
      \draw[axis] (-3.16,1.94)--(-3.32,2.67)
        node[right,font=\footnotesize]{time};
      \coordinate (origin) at (-2.82,-1.02);
      \draw[axis] (origin)--++(1.20,0) node[right,inner sep=2pt]{\(x\)};
      \draw[axis] (origin)--++(0,1.20) node[midway,left,inner sep=2pt]{\(y\)};
      \draw[axis] (0,0)--(-1.13,-.53);
      \draw[axis] (0,0)--(1.37,-.53);
      \node[ink,font=\footnotesize] at (.16,-.64) {null rays};
      \draw[frame] \sheet;
      \draw[slate!48,line width=.35pt] (-1.62,-.76)--(-1.62,2.39)
                                         (1.96,-.76)--(1.96,2.39);
      \node[ink,font=\large] at (-2.09,.85) {\(H\)};
      \node[ink,font=\large] at (2.43,.85) {\(O\)};
      \node[blueTooth!85!black,font=\bfseries] at (-1.06,.55) {1};
      \node[blueTooth!70!black,font=\bfseries] at (-1.06,0) {2};
      \node[redTooth!85!black,font=\bfseries] at (1.25,1.83) {3};
      \node[redTooth!70!black,font=\bfseries] at (1.25,2.29) {4};
    \end{scope}
  \end{scope}
\end{tikzpicture}%
}
\caption{\label{fig:cuts}In the null limit, the cuts of
\(H12\), \(H123\), \(H124\) and \(H1234\) lie on a single null plane.
The vector \(k^\mu\) is the future-directed null normal to the cut of \(H12\) transverse to this plane.
The vacuum Markov property~\cite{Markov} gives
\(I(3:4\mid H12)=0\).}
\end{figure}

In view of Eq.~\eqref{eq:delta}, our goal is to prove that the HRT entropies
for the configuration shown in Fig.~\ref{fig:cuts} satisfy
\begin{equation}\label{eq:test}
 I(1:2\mid H34)>I(1:2\mid H3)+I(1:2\mid H4).
\end{equation}
We call regions \(1,2,3,4\) in Fig.~\ref{fig:cuts} the \emph{tooth regions}.
We derive the leading term of \(\Delta\) analytically without specifying their exact shapes.

\PRLsubhead{The two null planes}
We work in pure \(\mathrm{AdS}_4\) in units \(4G_N=1\). In null
coordinates \(u=t-x\) and \(v=t+x\), the metric is
\[
 ds^2=z^{-2}(-du\,dv+dy^2+dz^2).
\]
The small parameter \(h\) sets the depth of each tooth along its null direction.
The shapes of the four tooth regions are described by smooth, nonnegative functions \(g_i(y)\).
We keep the \(g_i\) fixed as \(h\to0\). The regions do not overlap.
The edge of \(H12\) is \(u=v=0\). Adding \(i=3,4\) shifts it to \(u=-hg_i(y)\)
on \(v=0\). Removing \(i=1,2\) shifts it to \(v=-hg_i(y)\) on \(u=0\).
Write \(\gamma_X\) for the HRT surface~\cite{HRT} homologous to \(X\) and
\(\Phi_i(y,z)\) for the bulk extension of \(g_i(y)\).

\section{Perturbative evaluation of~HRT~areas}

For \(i=3,4\), the HRT surface of \(H12i\) is
\begin{equation}\label{eq:shape}
 \gamma_{H12i}=\{u=-h\Phi_i(y,z),\ v=0\}.
\end{equation}
The coordinates \((y,z)\) identify these surfaces isometrically with the same \(\mathbb H^2\).
For each of the four teeth, \(\Phi_i\) is the unique decaying solution of the
linear extremal surface equation
\begin{equation}\label{eq:jacobi}
 (\partial_y^2+\partial_z^2-2z^{-1}\partial_z)\Phi_i=0,
 \qquad \Phi_i(y,0)=g_i(y).
\end{equation}
For \(i=3,4\), the extrinsic curvature of \(\gamma_{H12i}\) along the transverse
null normal \(k\) with \(k^v=1\) equals its shear. Writing
\(\partial^a=\delta^{ab}\partial_b\) in \((y,z)\), we have
\begin{equation}\label{eq:initial}
 (\sigma_{H12i})^a{}_b
 =-\frac{h}{2}\left(\partial^a\partial_b
 -\frac{\delta^a_b}{z}\partial_z\right)\Phi_i.
\end{equation}
By linearity, \(\Phi_{34}=\Phi_3+\Phi_4\) and
\(\sigma_{H1234}=\sigma_{H123}+\sigma_{H124}\) hold exactly~\footnote{HRT surfaces
generally satisfy nonlinear partial differential equations. The key simplification
here is that for a cut of a boundary null plane in pure AdS, the extremal surface
equation is exactly linear.}.

\PRLsubhead{From \(\gamma_{H123}\) to \(\gamma_{H13}\)}
Equations~\eqref{eq:shape}--\eqref{eq:initial} determine \(\gamma_{H123}\),
\(\gamma_{H124}\) and \(\gamma_{H1234}\) exactly.
This method requires the entire entangling surface to lie on a single boundary
null plane. The entangling surface of \(H13\) has portions on both planes, so the method
does not give \(\gamma_{H13}\).

The key observation is that we can treat \(\gamma_{H13}\) as a perturbation of
\(\gamma_{H123}\). At the boundary, removing tooth region 2 displaces the
entangling surface by \(-h g_2(y)k^\mu\). In the bulk, we approximate
\(\gamma_{H13}\) by moving each point
of \(\gamma_{H123}\) along the null geodesic with initial tangent \(k^\mu\).
The signed affine parameter varies across the surface.
Raychaudhuri's equation governs the expansion along each null generator
and thus determines the resulting change in area.

Consider the first term in Eq.~\eqref{eq:delta},
\begin{equation}\label{eq:cmi}
 I(1:2\mid H3)=S_{H13}+S_{H23}-S_{H3}-S_{H123}.
\end{equation}
Starting from \(H123\), we remove 2 to get \(H13\), remove 1
to get \(H23\), or remove both to get \(H3\). This mixed second difference
measures how much the sum of the separate area changes exceeds the joint change.

We now deform the HRT surface \(\gamma_{H123}\) along the null geodesic
congruence generated by \(k^\mu\). The signed affine parameter \(\lambda(y,z)\)
may vary from point to point on \(\gamma_{H123}\). Let \(N(\lambda)\) denote the
surface obtained by this null deformation.
Our goal is to make the area of the deformed surface \(\tsurf_{H13}=N(\lambda)\)
as close as possible to that of the true HRT surface \(\gamma_{H13}\).
We can control the shape of \(\tsurf_{H13}\) by choosing the affine parameter
independently on each generator. A natural choice is to use \emph{exactly the
same deformation function} \(\lambda(y,z)\) for \(\gamma_{H123}\to\tsurf_{H13}\)
as for \(\gamma_{H12}\to\gamma_{H1}\).
The latter deformation is easy to compute because the entangling surfaces
of \(H12\) and \(H1\) lie on the same null plane \(u=0\).
Interchanging \(u\) and \(v\) in Eqs.~\eqref{eq:shape}--\eqref{eq:initial} gives
\(\lambda_2(y,z)=-h\Phi_2(y,z)\). We now prove that with this choice the areas
of \(\tsurf_{H13}\) and \(\gamma_{H13}\) agree through fourth order in \(h\).

\begin{theorem}[Approximating \(\gamma_{H13}\)]\label{thm:approx}%
For \(\lambda_2=-h\Phi_2\), the surface \(\tsurf_{H13}=N(\lambda_2)\)
has the same anchor as \(\gamma_{H13}\) and satisfies
\begin{equation}\label{eq:error}
 A(\tsurf_{H13})-A(\gamma_{H13})=o(h^4).
\end{equation}
\end{theorem}

\PRLhead{Proof}
We first show that at fixed \((y,z)\) the deformed surface \(\tsurf_{H13}\)
and the true HRT surface \(\gamma_{H13}\) differ in position by \(o(h^2)\).
Consider the first-order expansion. When the entangling surface lies on
two null sheets, the extremal surface equation is generally nonlinear,
with nonlinear terms of order \(h^2\) or higher.
To first order, our deformation simply adds the two exact solutions
\((-h\Phi_3,0)\) and \((0,-h\Phi_2)\) for \(\gamma_{H123}\) and \(\gamma_{H1}\).
Their sum solves the linearized equation~\eqref{eq:jacobi} with the required
boundary data. By uniqueness, \(\tsurf_{H13}\) and \(\gamma_{H13}\) agree to first order~\footnote{On tooth 2, \(k\to\partial_v\) and \(\lambda_2\to-hg_2\).
Elsewhere \(\lambda_2\to0\). Thus both surfaces are anchored at
\((u,v)=(-hg_3,-hg_2)\). For small \(h\) they are graphs over the same domain
and hence homologous.}.

Under \(h\mapsto-h\), both \(\gamma_{H13}\) and \(\tsurf_{H13}\) transform as
\((u,v)\mapsto(-u,-v)\). At fixed \((y,z)\), the coordinates \(u\) and \(v\)
on each surface are thus odd functions of \(h\). Their quadratic terms vanish,
so the two surfaces agree through second order.
By regularity, spatial derivatives commute with differentiation in \(h\).
The same argument therefore shows that the first spatial derivatives of
\(\gamma_{H13}\) and \(\tsurf_{H13}\) also agree through second order.
By stationarity at fixed anchor, the area difference is quadratic in the
displacement between the surfaces and hence \(o(h^4)\)~\footnote{A subtlety arises
near the AdS boundary, where the metric components diverge as \(z^{-2}\),
potentially amplifying the discrepancy between the deformed surface and the
true extremal surface. This issue is closely related to how a localized boundary
perturbation propagates across an extremal surface. Away from its boundary
support, the induced deformation decays as \(O(z^3)\) as \(z\to0\), as follows
from the indicial roots \(0\) and \(3\) of Eq.~\eqref{eq:jacobi}. Since the tooth
regions have disjoint supports, this decay suppresses the potentially divergent
mixed boundary contributions to the area variation.}~\footnotemark\edef\nullCutNote{\arabic{footnote}}.\PRLqed

Theorem~\ref{thm:approx} also applies to the approximations of \(\gamma_{H23}\) and \(\gamma_{H3}\).
With \(\lambda_1=-h\Phi_1\), these are
\(\tsurf_{H23}=N(\lambda_1)\) and \(\tsurf_{H3}=N(\lambda_1+\lambda_2)\), respectively.

\begin{table*}
\caption{\label{tab:delta}Leading terms from Eqs.~\eqref{eq:square}
and~\eqref{eq:sign} as \(h\to0\) at fixed \(d\).
The four teeth have centers \((c_i)=(-2,-1,-3d/2,3d/2)\) and full widths
\((w_i)=(0.3,0.3,d,d)\). With \(s_i=2(y-c_i)/w_i\), we take
\(g_i(y)\propto\exp[-1/(1-s_i^2)]\) for \(|s_i|<1\) and zero elsewhere,
normalized so that \(\int g_i(y)\,dy=1\).}
\begin{ruledtabular}
\begin{tabular}{ccccc}
\(d\) & \(I(1:2\mid H3)\) & \(I(1:2\mid H4)\) &
\(I(1:2\mid H34)\) & \(\Delta\) \\
\hline
0.0500 & \(0.26614\,h^4\) & \(0.11379\,h^4\) & \(0.45071\,h^4\) & \(-0.07078\,h^4\) \\
0.0250 & \(0.25426\,h^4\) & \(0.16550\,h^4\) & \(0.55058\,h^4\) & \(-0.13082\,h^4\) \\
0.0125 & \(0.26461\,h^4\) & \(0.21311\,h^4\) & \(0.67226\,h^4\) & \(-0.19454\,h^4\) \\
\end{tabular}
\end{ruledtabular}
\end{table*}

\begin{theorem}[Mixed area difference]\label{thm:mixed}%
For \(X\in\{3,4,34\}\), the leading contribution to the conditional
mutual information is quartic in \(h\),
\begin{equation}\label{eq:square}
 I(1:2\mid HX)=h^2\int_{\mathbb H^2}\Phi_1\Phi_2
 |\sigma_{H12X}|^2\,dA_0+o(h^4),
\end{equation}
where \(dA_0=dy\,dz/z^2\).
\end{theorem}

\PRLhead{Proof}
It suffices to consider \(X=3\).
By Theorem~\ref{thm:approx}, Eq.~\eqref{eq:cmi} is a mixed second difference of areas
on one null hypersurface up to \(o(h^4)\). Write \(a(\lambda)=dA(\lambda)/dA_0\)
along each generator. In a parallel-transported transverse frame in pure
\(\mathrm{AdS}_4\), the Raychaudhuri and Sachs equations reduce to
\[
 \theta'=-\tfrac12\theta^2-|\sigma|^2,\qquad \sigma'=-\theta\sigma.
\]
With \(a'=\theta a\), these give \(a''=a(\tfrac12\theta^2-|\sigma|^2)\)
and hence \(a'''=0\). Since \(a(0)=1\) and extremality gives \(a'(0)=0\),
we obtain, before the first focal point,
\begin{gather}
 a(\lambda)=1-\tfrac12\lambda^2|\sigma_{H123}|^2,\notag\\
 a(\lambda_1)+a(\lambda_2)-a(\lambda_1+\lambda_2)-a(0)
 =\lambda_1\lambda_2|\sigma_{H123}|^2.\label{eq:mixed}
\end{gather}
Substituting \(\lambda_i=-h\Phi_i\) and integrating
against \(dA_0\) gives Eq.~\eqref{eq:square}~\footnote[\nullCutNote]{Along each generator, the
area element depends on the local value of \(\lambda(y,z)\) and is independent
of its first spatial derivatives. The terms \(k\,\partial_a\lambda\) in the
tangent vectors drop out of the induced metric because \(k\) is null and
orthogonal to the cut. Even if \(\lambda\) oscillates rapidly over short
coordinate intervals, making the surface appear rough in these coordinates,
the resulting large gradients contribute no extra area.}.\PRLqed

\section{Violation of the conditional Ingleton inequality}

From Theorem~\ref{thm:mixed}, we know that the shear adds linearly
and enters the area difference quadratically.
Since \(I(3:4\mid H12)=0\), the condition \(\Delta\geq0\) would require at leading order
\begin{equation}\label{eq:bound}
 \begin{split}
 &\int_{\mathbb H^2}\Phi_1\Phi_2
 \bigl(|\sigma_{H123}|^2+|\sigma_{H124}|^2\bigr)\,dA_0\\
 &\quad\geq\int_{\mathbb H^2}\Phi_1\Phi_2
 |\sigma_{H123}+\sigma_{H124}|^2\,dA_0.
 \end{split}
\end{equation}
If the shears were equal and nonzero, the right-hand side would be twice
the left-hand side. The violation comes from the \emph{cross term},
\begin{equation}\label{eq:sign}
 \Delta=-2h^2\int_{\mathbb H^2}\Phi_1\Phi_2
 \operatorname{tr}(\sigma_{H123}\sigma_{H124})\,dA_0+o(h^4).
\end{equation}

The final step is to choose shapes that violate inequality~\eqref{eq:bound}.
We keep 1 and 2 fixed and choose tooth regions 3 and 4
to have the same narrow shape. We place them close together but disjoint,
far from 1 and 2. At depths large compared with their separation, they
produce nearly identical shear. The weight \(\Phi_1\Phi_2\) suppresses
contributions from regions near the boundary where
\(\operatorname{tr}(\sigma_{H123}\sigma_{H124})\) is negative.
For sufficiently narrow, closely spaced teeth, the integral in Eq.~\eqref{eq:sign}
is therefore positive.
Thus \(\Delta(h)<0\) for sufficiently small \(h>0\).

We also provide a numerical example in Table~\ref{tab:delta}, which shows
that the coefficient of \(h^4\) in \(\Delta\) is negative for all three
values of \(d\).

Fix such an \(h>0\). With a common UV cutoff, the ten entropies in
\(\Delta\) vary continuously as the spacelike Cauchy slice approaches
the null configuration. The HRT entropies therefore violate the conditional
Ingleton inequality by a finite amount on sufficiently nearby spacelike
Cauchy slices.

\section{Discussion}

In this work, we have constructed five regions on a single boundary
Cauchy slice in the AdS\(_4\) vacuum whose HRT entropies violate the
conditional Ingleton inequality, demonstrating that boundary entanglement
alone can reveal geometric information about the bulk time direction.
Five is the minimum number of regions required for such a distinction,
since all HEIs involving fewer regions are known to hold for
HRT~\cite{Bao:2015bfa,Wall:2012uf}. Indeed, in our construction, merging
any two regions (including the purifier) restores a purely spatial
geometric description of the resulting entropies. Only when the global
five-party entanglement structure is resolved does bulk time become
indispensable. The violation of an RT inequality thus admits a kinematic
interpretation within holography, signaling the impossibility of a common
spatial description even in a static bulk. Understanding the interplay between the information-theoretic
structure of multipartite entanglement and the dynamics of spacetime
opens an intriguing avenue for future research.

{\looseness=-1
Another important question is how to construct microscopic models of
holography that reproduce the HRT formula. Graph models generate precisely
the RT entropy cone~\cite{Bao:2015bfa} and thus cannot reproduce the
entropies of our counterexample. A natural generalization is to consider
hypergraph models~\cite{Bao:2020zgx}, in which a single hyperedge can
connect arbitrarily many vertices. For five parties, however, the
hypergraph entropy cone is strictly contained in the stabilizer entropy
cone~\cite{Walter:2020zvt,Bao:2020mqq}. Since all stabilizer states obey
the conditional Ingleton inequality~\cite{Linden:2013kal,Song:2026kzi},
neither hypergraph models nor stabilizer tensor networks can reproduce
the full range of HRT entropies~\footnote{For a fixed boundary
configuration, the violation already occurs at order \(1/G_N\), without
invoking the \(O(1)\) quantum corrections from bulk
fields~\cite{Faulkner:2013ana}.}.
Exploring more general microscopic models may shed light on the role of
magic in holography~\cite{Cao:2023mzo,Cao:2024nrx} and, in particular,
on how much magic is required to reproduce HRT entropies.\par}

A key idea in our proof is to probe bulk geometry by studying how
entanglement entropy varies as we deform boundary regions. A familiar
example is differential entropy in AdS\(_3\), which reconstructs the
lengths of closed spacelike bulk curves from variations of boundary
interval entropies~\cite{CzechOlivasWang,Balasubramanian:2013lsa}.
In AdS\(_4\), Eq.~\eqref{eq:sign} shows that such variations can also
probe the extrinsic curvature of HRT surfaces through the relative
alignment of their null shears. This offers a way to study how extremal
surfaces are embedded in the bulk even when they share the same
intrinsic geometry. Since the shear of a null congruence vanishes
identically in three spacetime dimensions, this mechanism for violating
an RT inequality has no counterpart in AdS\(_3\), consistent with
earlier analytic and numerical results~\cite{Czech:2019lps,Grado-White:2024gtx}.

The relative alignment of the two shears has a simple boundary signature.
Applying the vacuum Markov property~\cite{Markov} to each null plane,
we find that Eq.~\eqref{eq:delta} can be written as
\begin{equation}\label{eq:fourfold}
 \Delta=-I(1:2:3:4\mid H)
 =\sum_{X\subseteq\{1,2,3,4\}}(-1)^{|X|}S_{HX},
\end{equation}
where \(I\) is the conditional four-partite information \(I_4\).
This mixed fourth-order finite difference isolates the joint response
to four deformations, two along each null direction. The four-point
function of displacement operators on the replica defect and its relation
to light-ray operators~\cite{Balakrishnan:2019gxl} suggest a way to
compute this response directly in the CFT. In the bulk,
Eq.~\eqref{eq:sign} relates this response to the relative alignment of
the null shears of two intrinsically identical extremal surfaces.
For our choice of regions, this alignment gives \(\Delta\) a sign
incompatible with any RT geometry. The distinction between space
and spacetime is thus encoded in how vacuum entanglement varies across
regions of a single boundary Cauchy slice.

\leanverifiedbox{%
  The Lean formalization verifies both theorems and the
  analytic expressions for all four columns of \mbox{Table~\ref{tab:delta}}.
  For \emph{every} \(0<d\leq 0.05\), it proves that
  the leading coefficient of \(\Delta\) is strictly negative and that
  the violation persists on nearby spacelike boundary Cauchy slices.
  The 12 decimal values were computed numerically, outside Lean,
  and independently reproduced.
  The \href{https://github.com/eli-root/rt-hrt-4d-counterexample}{Lean code}
  can be accessed via Ref.~\cite{Root:2026hrt}.}

{\spaceskip=\fontdimen2\font plus \fontdimen3\font minus 0.16em
\PRLnote{Note added.}
We found our counterexample independently on December~24, 2026.
Eli~Root posted the original version of our proof on GitHub the following day~\cite{Root:2026hrt}.
On December~25, we learned that Arhan~Canli (Quantavane) had posted
a similar counterexample on GitHub on December~23, 2026~\cite{Canli:2026hrt}.
After completing this draft, we learned of Ennoura's
paper~\cite{Ennoura:2026vacuum}, which overlaps substantially with ours
and appeared on arXiv on December~29, the day we submitted our paper.
We acknowledge the priority of both Canli~\cite{Canli:2026hrt} and
Ennoura~\cite{Ennoura:2026vacuum} for the overlapping results.\looseness=-2\par}

\section*{Acknowledgments}

We thank Bartek~Czech for reading the manuscript and offering helpful
suggestions, and Joydeep~Naskar for useful discussions.
We are grateful to Arhan~Canli for letting us know that
he too had found a counterexample.

\PRLnote{AI usage statement}
The AI systems Claude and \mbox{ChatGPT} found the numerical counterexample,
helped develop and cross-check the proof, and wrote the Lean
formalization. The authors developed the conceptual framework,
guided the research, and take full responsibility for all results
and conclusions.

\interlinepenalty=10000
\bibliography{HRT_References}
\end{document}